\documentclass[12pt,preprint,superscriptaddress,aps,nofootinbib]{revtex4-2}

\usepackage[T1]{fontenc}
\usepackage[utf8]{inputenc}
\usepackage{lmodern}
\usepackage{graphicx}
\usepackage{amssymb,amsmath}
\usepackage{color}

\newcommand{\be}{\begin{equation}}
\newcommand{\ee}{\end{equation}}
\newcommand{\sech}{\operatorname{sech}}

\begin{document}

\title{Two-field solitons as an analogue of Karch--Randall de Sitter branes}
\author{F. A. Brito}
\email{fabrito@df.ufcg.edu.br (corresponding author)}
\affiliation{Departamento de F\'\i sica, Universidade Federal de Campina Grande,
Caixa Postal 10071, 58429-900 Campina Grande, Para\'\i ba, Brazil}
\author{M. L. F. Freire}
\affiliation{Departamento de F\'\i sica-CCT, Universidade Estadual da Para\'\i ba,
Juv\^encio Arruda S/N, Campina Grande, Para\'\i ba, Brazil}

\begin{abstract}
We show that BPS solutions of a two-field model with $Z_2\times Z_2$ symmetry
provide an exact analogue of a de Sitter brane in four dimensions. On the
outer branch of the first-order equations, bounded by a boundary that plays the
role of the brane, the fluctuation problem of the second field coincides with
the graviton problem of the Karch--Randall brane in $AdS_4$. The brane tension
is set by the boundary value of the first field, and its ratio to the critical
value is the Lorentz factor of the brane. In the limit of a flat bulk the
construction reduces to the Vilenkin--Ipser--Sikivie wall, which can also be
reached as the thin-wall limit of the ordinary kinks. For $\lambda/\mu>2$ the probe profile of the second field is the warp factor of Goetz's thick de Sitter wall
of four-dimensional Einstein--scalar gravity, so that the graviton potential of
that wall is the soliton fluctuation potential. The soliton profiles are exact
functions of the velocity and the Lorentz factor of an observer with constant
proper acceleration $H$, the Hubble rate of the brane, and the Unruh temperature
of the orbit equals the Gibbons--Hawking temperature of the brane. \end{abstract}

\keywords{solitons; domain walls; de Sitter branes; Unruh temperature; de Sitter entropy}

\maketitle

\section{Introduction}\label{intro}

Domain walls in models of two coupled real scalar fields with a BPS structure
have been studied extensively, both for their rich spectrum of solutions and
because the second field can develop a nontrivial profile inside the wall,
giving rise to walls with internal structure
\cite{witten85,mackenzie88,morris98,brs,bb97,edels,bsr95,brsE,bbb,bb00a,bb00b,bb01}.
Their orbits in field space and their stability have been analyzed in detail
\cite{rajaraman,bnrt,trialorbit,kinkmanifolds}; for the model studied here the
complete family of kink orbits, and with it the kink moduli space, was obtained
in Ref.~\cite{kinkvariety}.
Such configurations are natural field-theoretic models of branes. In the
Randall--Sundrum scenario \cite{rs2} the graviton is localized by a
volcano-type Schr\"odinger potential; when the brane carries a positive
cosmological constant, as in the Karch--Randall de Sitter brane \cite{kr}, the
potential develops a gap that separates a normalizable zero mode from a
continuum of massive modes \cite{garriga00,kehagias02}. Thick versions of
these branes can be obtained from domain walls coupled to gravity
\cite{dewolfe00,gremm00,csaki00,Brito:2001hd,kks02}, including de Sitter (bent)
branes \cite{wang02,afonso06,bbl06,palkar09} and thick Karch--Randall branes
with transitions between anti-de Sitter, flat and de Sitter branes
\cite{bbg04}. The simplest gravitating de Sitter wall is the
Vilenkin--Ipser--Sikivie (VIS) domain wall in four-dimensional flat spacetime
\cite{vilenkin83,ipser84,vilenkin85,vilenkinshellard}: its worldvolume is
$dS_3$, and every point of the wall is uniformly accelerated. In a bulk with a
negative cosmological constant, the de Sitter Karch--Randall brane has a
tension above the critical (Randall--Sundrum) value \cite{kr}; in the
classification of gravitating domain walls by Cveti\v{c}, Griffies and Soleng
such walls are non-extreme, with an energy density above that of the extreme
(supersymmetric) wall \cite{cgs93,cvetic97}. The VIS wall is the limit of this
family in which the bulk becomes flat.

The idea that gravitational and thermal properties of horizons can be
reproduced, or even explained, by systems without dynamical gravity has a long
history. Analogue models, starting with Unruh's acoustic black hole
\cite{unruh81}, realize horizons, Hawking radiation and Unruh temperatures in
fluids and condensates \cite{barcelo11,volovikbook}; in the thermodynamic and
entropic views of gravity, Einstein's equations themselves follow from the
area law and the Unruh temperature of local Rindler horizons
\cite{jacobson95,padmanabhan10,verlinde11}. In analogue systems the entropy
associated with the horizon also obeys an area law: for acoustic black holes in
Bose--Einstein condensates the entropy of the $(1+1)$-dimensional analogue was
computed in Ref.~\cite{rinaldi11}, and in Ref.~\cite{abp16} it was shown that
it takes the Cardy form and reproduces the area law of the higher-dimensional
acoustic black hole, in analogy with the Kerr/CFT correspondence. The present
work belongs to this line: a $(1+1)$-dimensional soliton, through its own
temperature, reproduces the horizon entropy of a higher-dimensional
gravitating object.

In previous investigations by some of the present authors
\cite{Brito:2012gp,Bazeia:2016pra,Paulino:2022amx}, temperature was introduced in
field theories with domain walls by identifying the thickness of the wall with
an acceleration in field-configuration space: the orbit of a BPS soliton was
interpreted as the trajectory of a Rindler observer, and the associated Unruh
temperature \cite{unruh76,crispino08} was related to the parameters of the
model. That identification
relied on a small-velocity approximation.

In this paper we show that, for the two-field model of
Refs.~\cite{brs,bb97,edels,bsr95,brsE,bbb}, these ideas can be made exact and combined
consistently. The analogue object is a Karch--Randall de Sitter brane in four
dimensions. Two classes of BPS solutions
are involved. The ordinary kinks connect the two vacua; they form a family
degenerate in energy and parametrized by a modulus \cite{kinkvariety}, and for
a large ratio $N^2=\lambda/\mu$ of the couplings one field forms a kink of width
$1/(\lambda a)$ while the second extends over the much larger thickness
$\delta=1/(\mu a)$. The first-order equations also have an outer branch, on
which the first field lies outside the interval between the vacua; it is
bounded by a boundary, the analogue of the brane, at which the value of the
first field is fixed. Our main results are the following.

(i) For $N^2=2$ the outer branch reproduces exactly the graviton problem of the
de Sitter Karch--Randall brane in $AdS_4$: the second field is the normalizable
zero mode of a potential that coincides term by term with the Karch--Randall
volcano, including the $\delta$-function at the brane, and the continuum starts
at $H^2$, with $H=2/\delta$ the Hubble rate of the brane. The boundary value of
the first field fixes the brane tension, and the ratio $\sigma/\sigma_{\rm ext}$
to the critical tension is the Lorentz factor of the brane. The full coupled
fluctuation operator is non-negative with the boundary condition of the brane,
and beyond the probe approximation the zero mode, which is the modulus of the
solutions, and the gap survive; the solutions exist as long as the modulus
satisfies a simple bound.

(ii) In the limit of a flat bulk the Karch--Randall brane becomes the VIS wall.
The same wall is also obtained, with the same Hubble rate $H=2/\delta$, as the
thin-wall limit of the ordinary kinks, without any boundary; there the zero
mode is the modulus of the kink family, and the shape modes of the kink turn
into resonances that become increasingly sharp relative to their energy in the
thin-wall limit. For $N^2>2$ the probe profile of the second field (the zero mode of its fluctuation
problem on the Type I kink) is also the warp factor of an exact thick
de Sitter wall of four-dimensional Einstein gravity with a real scalar field,
namely the wall found by Goetz \cite{goetz90}, so that the graviton potential of this gravitating wall coincides with the fluctuation potential of the soliton at any thickness.

(iii) Using a time coordinate related to Rindler time by the Gudermannian map,
we show that the soliton profiles are exact functions of the velocity and the Lorentz factor of an observer with constant proper acceleration, without the
small-velocity approximation of previous work. On the outer branch the
acceleration equals $H$ everywhere and the brane sits at a fixed rapidity; the
Karch--Randall relation between tension, Hubble rate and AdS radius becomes an
identity of the orbit. For the ordinary kinks the acceleration tends to $H$
outside the core.

(iv) The resulting Unruh temperature equals the Gibbons--Hawking temperature of
the brane, $T_U=T_{GH}=1/(\pi\delta)$, which in the AdS bulk is also the
Deser--Levin temperature of the accelerated brane. With the vacuum entropy
density of Refs.~\cite{volo0,volo}, in $2+1$ dimensions this is the temperature at which the bulk entropy of the Hubble volume equals the horizon
entropy; the latter can also be written in Cardy form with the temperature
associated with the soliton orbit. Within this prescription the condition
singles out a four-dimensional bulk and, on the outer branch, $N^2=2$. The
equality of the worldvolume entropy with the area of the bulk horizon, on the
other hand, is geometric and independent of this prescription.

The construction is an analogue: the $(1+1)$-dimensional model
contains no dynamical gravity, and quantities such as Newton's constant are not
determined by it. What it provides is an exact correspondence between the
spectral and kinematical structure of the soliton and that of the gravitating
brane. The gravitating thick wall of Sec.~\ref{wall} is a solution of a
separate four-dimensional theory, Goetz's thick wall, whose scalar is a
redefinition of the soliton field.

The paper is organized as follows. Sec.~\ref{model} presents the model, the
family of kinks and the outer branch, and Sec.~\ref{fluct} their fluctuation
spectra, including the full coupled problem. Sec.~\ref{wall} establishes the
correspondence with the Karch--Randall brane and its flat-bulk limit, the VIS
wall, and explains the role of the dimension. Sec.~\ref{rindler} gives the
exact Rindler interpretation of the orbits, and Sec.~\ref{holo} discusses
temperature and entropy. Sec.~\ref{concl} contains our conclusions.

\section{The model and its BPS orbits}\label{model}

Consider the model with $Z_2\times Z_2$ symmetry defined by the superpotential
\cite{brs,bb97,edels,bsr95,brsE,bbb}
\be\label{W}
W=\lambda\left(\frac{\phi^{3}}{3}-a^{2}\phi\right)+\mu\phi\chi^{2},
\ee
with scalar potential $V=\frac12(W_\phi^2+W_\chi^2)$,
\be\label{V}
V(\phi,\chi)=\frac{1}{2}\lambda^{2}(\phi^{2}-a^{2})^{2}
+\lambda\mu(\phi^{2}-a^{2})\chi^{2}
+\frac{1}{2}\mu^{2}\chi^{4}+2\mu^{2}\phi^{2}\chi^{2}.
\ee
Static solutions of the first-order equations
\be\label{bps}
\phi'=W_{\phi}=\lambda(\phi^2-a^2)+\mu\chi^2,\qquad
\chi'=W_{\chi}=2\mu\phi\chi
\ee
are BPS, with energy $E_{\rm BPS}=|\Delta W|=\frac43\lambda a^3$ in the sector
connecting the vacua $(\pm a,0)$. They include the Type I solution
\be\label{typeI}
\phi=-a\tanh(\lambda a x),\qquad \chi=0,
\ee
and, for $\lambda/\mu>2$, the Type II solution on an elliptic orbit,
\be\label{typeII}
\phi=-a\tanh(2\mu a x),\qquad
\chi=\pm a\sqrt{\frac{\lambda}{\mu}-2}\;\sech(2\mu a x).
\ee

\textit{General orbits.} Writing $N^2\equiv\lambda/\mu$, the equation
$d\phi/d\chi=W_\phi/W_\chi$ admits an integrating factor, and its solutions form
the one-parameter family of orbits
\be\label{exact-orbit}
\phi^2+\frac{\chi^2}{N^2-2}+C\,\chi^{N^2}=a^2 .
\ee
This family was obtained by Alonso Izquierdo, Gonz\'alez Le\'on and Mateos
Guilarte in their analysis of the kink variety of this model \cite{kinkvariety}
(Eq.~(11) there, with $\sigma=2\mu/\lambda=2/N^2$ in our normalization and the
integration constant $c$ related to $-C$); there it is also recalled that the
integration of the flow equations reduces to quadratures in parabolic
coordinates in field space (see Ref.~\cite{kinkvariety} and references therein). For $N^2>2$, $C=0$ is the elliptic orbit of the Type II solution and $C\to\infty$
approaches the Type I segment $\chi=0$; negative $C$ gives orbits outside the
ellipse. All members
with $C>C_c=-2a^{2-N^2}/[(N^2-2)N^{N^2}]$ connect $(\pm a,0)$ and are BPS with
the same energy (for $C=C_c$ the orbit reaches the saddle points $(0,\pm Na)$ of
$W$), so that $C$, together with the center of the kink, parametrizes the
kink moduli space \cite{kinkvariety}. Earlier studies of orbits in this class of
models include Refs.~\cite{rajaraman,bnrt,trialorbit}.

\begin{figure}[ht]
\centering
\includegraphics[width=0.75\textwidth]{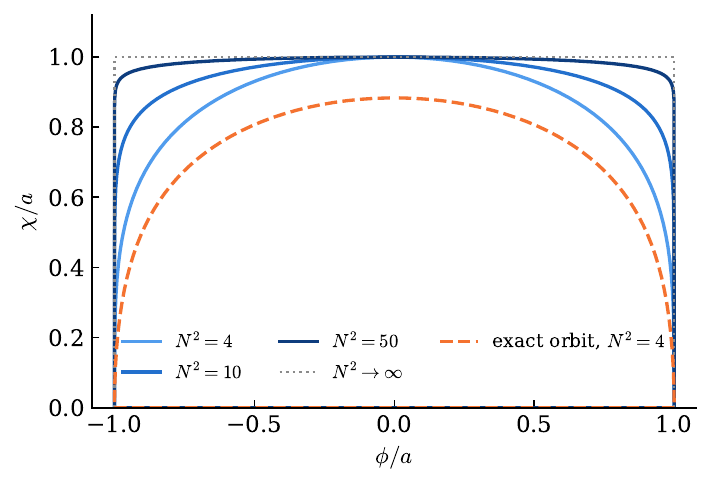}
\caption{The non-elliptic orbits $\phi^2+a^2(\chi/a)^{N^2}=a^2$, $N^2=\lambda/\mu$, valid
for $N^2\gg1$, for several values of $N^2$ (solid). As $N^2\to\infty$ they approach a square orbit (dotted).
Dashed: the exact orbit \eqref{exact-orbit} for $N^2=4$ with the same
$C=a^{2-N^2}$.}
\label{fig1}
\end{figure}

\textit{Non-elliptic orbits.} For $N^2\gg1$ the term $\chi^2/(N^2-2)$ in
Eq.~\eqref{exact-orbit} is of order $1/N^2$, and the family reduces to
$\phi^2+C\chi^{N^2}=a^2$. Its solutions are
$\phi=-a\tanh(\lambda ax)$, $\chi=\chi_0[\sech(\lambda ax)]^{2/N^2}$ with
$\chi_0=(a^2/C)^{1/N^2}$: in this regime the modulus $C$ only fixes the amplitude
of $\chi$. Without loss of generality we take $C=a^{2-N^2}$, i.e.\ $\chi_0=a$, which
gives the orbit
\be\label{hyper-orbit}
\phi^2+a^2\left(\frac{\chi}{a}\right)^{N^2}=a^2 ,
\ee
which approaches a square orbit as $N^2\to\infty$ (Fig.~\ref{fig1}). To the same
order the term $\mu\chi^2$ in Eq.~\eqref{bps} is negligible and the equations
decouple, $\phi'=\lambda(\phi^2-a^2)$, $\chi'=2\mu\phi\chi$, with solution
\be\label{sol}
\phi=-a\tanh(\lambda ax),\qquad
\chi=a\exp\!\left[2\mu\!\int\!\phi\,dx\right]=a\left[\sech(\lambda ax)\right]^{2/N^2},
\ee
where the integration constant was fixed by the orbit \eqref{hyper-orbit}, which the pair \eqref{sol} satisfies. Here $\phi$ has the width $1/(\lambda a)$
of the Type I kink, while $\chi$ decays on the longer scale
\be\label{delta}
\delta\equiv\frac{1}{\mu a},\qquad \chi\simeq 2^{2/N^2}a\,e^{-2|x|/\delta}\quad(|x|\gg\delta/N^2).
\ee
We call the regime $N\to\infty$ at fixed $\delta$ the thin-wall limit. The exact
orbit \eqref{exact-orbit} with $N^2=4$ is shown in Fig.~\ref{fig1} for comparison;
in what follows we use the exact BPS solutions whenever the results are not
analytic.

\textit{The outer branch.} With $\chi=0$, the first of Eqs.~\eqref{bps} has,
besides the kink \eqref{typeI}, solutions with $|\phi|>a$,
\be\label{outer}
\phi=-a\coth[\lambda a(x+x_0)],\qquad x\geq0,\quad x_0>0 ,
\ee
which start at the value $\phi_b=-a\coth(\lambda ax_0)<-a$ and approach the vacuum
$(-a,0)$ as $x\to\infty$. Such a solution cannot be continued to $x<0$ without a
singularity; we take $x=0$ as a boundary at which the value of $\phi$ is fixed,
$\phi(0)=\phi_b$, while $\chi$ is free. The configuration on the whole line is
obtained by the reflection $\phi(-x)=-\phi(x)$, $\chi(-x)=\chi(x)$, so that $\phi$
jumps by $2|\phi_b|$ at $x=0$; this requires a source localized at $x=0$, which
plays the role of the brane, in the same way as the $Z_2$ orbifold of the
Randall--Sundrum and Karch--Randall constructions \cite{rs2,kr}. We
describe the brane by a boundary term equal to the superpotential, the analogue
of the brane-tension term, so that the energy on $x\geq0$ is
\be\label{Etot}
E_{\rm tot}=\int_0^\infty\!dx\left[\tfrac12\phi'^2+\tfrac12\chi'^2+V\right]
+W\big(\phi(0),\chi(0)\big)
=\int_0^\infty\!dx\,\tfrac12\left|\Phi'-\nabla W\right|^2+W(-a,0)
\ee
(on the whole line the boundary term is the jump
$W(\Phi(0^+))-W(\Phi(0^-))=2W(\phi_b,\chi_b)$ across the brane). Varying
$E_{\rm tot}$ with $\phi(0)$ fixed gives the boundary condition
$\chi'(0)=W_\chi(0)$, which every solution of Eqs.~\eqref{bps} satisfies, and
$E_{\rm tot}=W(-a,0)$ does not depend on $\chi_b$. Without the boundary term the
natural condition would be $\chi'(0)=0$, which BPS solutions with $\chi_b\neq0$
violate, and the bulk field energy $E=W(-a,0)-W(\phi_b,\chi_b)$ would grow with
$\chi_b$ ($dE/d\chi_b=2\mu|\phi_b|\chi_b$); in the probe limit $E$ equals
$\frac{\lambda a^3}{3}(c-1)^2(c+2)$ with $c=|\phi_b|/a$. The brane, its tension
and the degeneracy in $\chi_b$ are thus encoded in this boundary term, which we
introduce as an input, as the brane action is in the Karch--Randall model.
The analogy with the brane action is variational: the term imposes the
boundary condition and makes $\chi_b$ a flat direction, but its value is not the
tension. In the probe limit $2W(\phi_b,0)=2\lambda a^3(c-c^3/3)$ changes sign at
$c=\sqrt3$, whereas the tension of the dictionary of Sec.~\ref{wall},
$\kappa^2\sigma=8\mu|\phi_b|$, is positive.

In the probe limit $\chi$ is again given by $\chi=\chi_b\exp[2\mu\int_0^x\phi\,dx]$,
\be\label{chi-outer}
\chi=\chi_b\left[\frac{\sinh(\lambda ax_0)}{\sinh[\lambda a(x+x_0)]}\right]^{2/N^2},
\ee
with $\chi_b=\chi(0)$. The case $N^2=2$, i.e.\ $\lambda=2\mu$ and
$\lambda a=2\mu a=H$, will be central below. Then
$\chi=\chi_b\sinh(Hx_0)/\sinh[H(x+x_0)]$, and the orbit is the hyperbola
\be\label{hyperbola}
\phi^2=a^2\left(1+\frac{\chi^2}{\chi_n^2}\right),\qquad \chi_n=\chi_b\sinh(Hx_0).
\ee
Beyond the probe limit, Eq.~\eqref{exact-orbit} with $N^2\to2$ (the integrating
factor degenerates into a logarithm) gives the exact orbits of the full
system,
\be\label{orbit-N2}
\phi^2-a^2=\chi^2\ln\frac{\chi}{\chi_*},\qquad
\ln\frac{\chi_b}{\chi_*}=\frac{\phi_b^2-a^2}{\chi_b^2},
\ee
with $\chi_*\to0$ in the probe limit $\chi_b\to0$. Along an orbit $\chi$
decreases monotonically while $\phi<0$, and the minimum of $\chi^2\ln(\chi/\chi_*)$
is $-\chi_*^2/2e$, at $\chi=\chi_*/\sqrt e$. Hence the solution reaches the vacuum
$(-a,0)$ if and only if
\be\label{bound}
\chi_*< a\sqrt{2e} .
\ee
For $\chi_*=a\sqrt{2e}$ the orbit is a separatrix: it reaches $\phi=0$ at
$\chi=\sqrt2\,a$, which is a critical point of $W$ ($W_\phi=W_\chi=0$ for
$\lambda=2\mu$, one of the points $(0,\pm Na)$), and the solution approaches it
only asymptotically, at the rate $\sqrt2H$ along its stable direction
$\phi=-(\chi-\sqrt2\,a)$. This point is a saddle of $W$ and a further zero (vacuum) of $V$, degenerate in
energy with $(\pm a,0)$, so the separatrix belongs to a different asymptotic sector, with
$E_{\rm tot}=W(0,\sqrt2\,a)=0$. For larger $\chi_*$ the field $\phi$ vanishes at finite $x$,
after which $\chi$ grows and the solution runs away. We have checked this criterion by direct
integration of Eqs.~\eqref{bps} (Fig.~\ref{fig5}b).

\section{Fluctuations}\label{fluct}

\begin{figure}[ht]
\centering
\includegraphics[width=\textwidth]{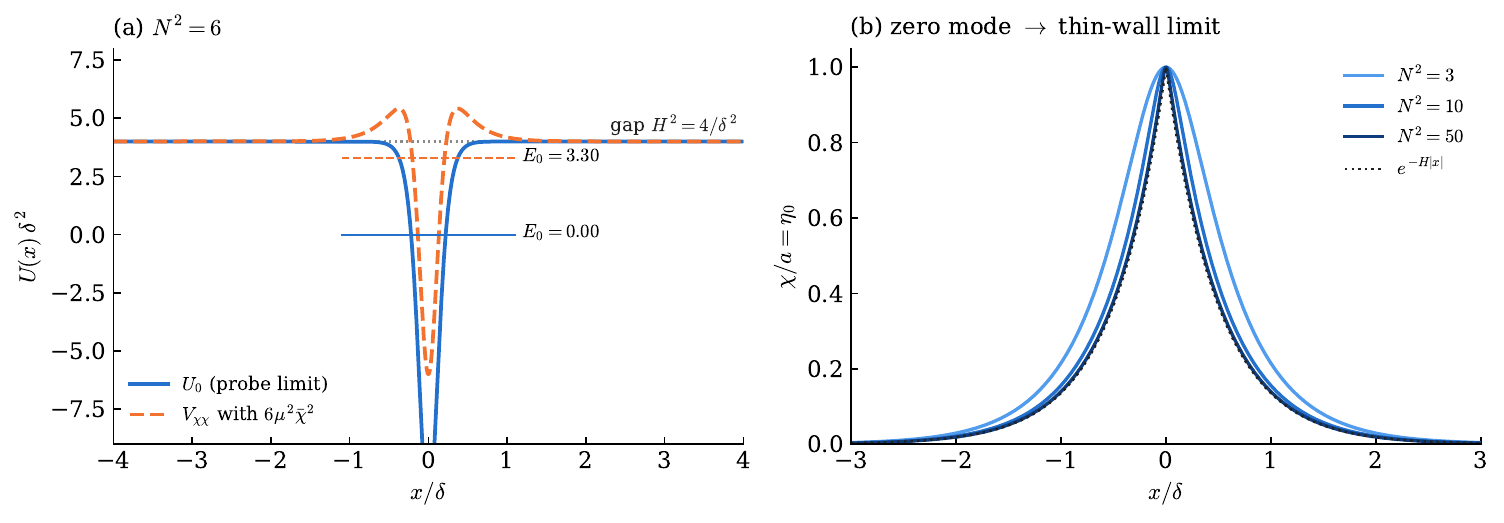}
\caption{(a) Schr\"odinger-like potentials with a gap $H^2=4/\delta^2$ for
$N^2=6$: the probe potential $U_0$, Eq.~\eqref{U0} (solid), whose single bound
state is the zero mode $E_0=0$, and $V_{\chi\chi}$ including the self-interaction
$6\mu^2\bar\chi^2$ (dashed), whose lowest level is lifted to
$E_0\simeq3.30/\delta^2$ when the mixing with $\phi$ is ignored ($\bar\chi$ is the
profile \eqref{sol}). Horizontal
segments mark the bound-state energies. (b) The zero mode $\eta_0=\chi/a$ for
increasing $N^2$, approaching the thin-wall profile $e^{-H|x|}$ (dotted).}
\label{fig2}
\end{figure}

\textit{Probe sector.} Treating $\chi$ as a probe on the kink $\phi$ (the same
approximation used to decouple the equations), its fluctuations
$-\eta''+U_0\eta=E\eta$ are governed by $U_0=V_{\chi\chi}|_{\chi=0}$:
\be\label{U0}
U_0(x)=2\lambda\mu(\phi^2-a^2)+4\mu^2\phi^2
=H^2\left[1-\left(1+\frac{N^2}{2}\right)\sech^2\!\left(\frac{N^2x}{\delta}\right)\right],
\qquad H\equiv\frac{2}{\delta}=2\mu a .
\ee
This is a P\"oschl--Teller potential,
$U_0=H^2-\kappa^2\ell(\ell+1)\sech^2(\kappa x)$, with $\kappa=N^2/\delta$ and
$\ell=2/N^2$. For $N^2>2$ it has exactly one bound state, at
$E_0=H^2-\kappa^2\ell^2=0$, with wave function
$\eta_0\propto[\sech(N^2x/\delta)]^{2/N^2}=\chi(x)/a$. The field $\chi$ is thus
the normalizable zero mode of its own fluctuation problem, separated from the
continuum by the gap $H^2$, for every $N$ (Fig.~\ref{fig2}). The name $H$
anticipates its interpretation in Sec.~\ref{wall}.

If instead one evaluates $V_{\chi\chi}=2\lambda\mu(\phi^2-a^2)+4\mu^2\phi^2+6\mu^2\chi^2$
on the background, the self-interaction term $6\mu^2\chi^2$ lifts the bound
state into the gap: for $N^2=6$, to $E\simeq3.30/\delta^2\simeq0.83H^2$ on the
decoupled profile \eqref{sol} (Fig.~\ref{fig2}a), and to
$E\simeq2.16/\delta^2\simeq0.54H^2$ on the exact orbit with $C=a^{2-N^2}$. As we now show, this is an artifact of ignoring the mixing
$V_{\phi\chi}=4\mu(\lambda+2\mu)\phi\chi$.

\textit{Full fluctuation problem.} Let $\Phi=(\phi,\chi)$ be any BPS solution on
the orbits \eqref{exact-orbit}, and $\eta=(\eta_\phi,\eta_\chi)$ its fluctuations,
$-\eta''+V_{ij}\eta_j=E\eta_i$. Since $\Phi'=\nabla W$, $(W_{ij})'=W_{ijk}W_k$ and
$V_{ij}=W_{ik}W_{kj}+W_kW_{kij}$, the operator factorizes,
\be\label{SdagS}
-\frac{d^2}{dx^2}\,\mathbb{I}+V_{ij}=S^\dagger S,\qquad
S=-\frac{d}{dx}\,\mathbb{I}+W_{ij},\qquad
W_{ij}=\begin{pmatrix}2\lambda\phi&2\mu\chi\\2\mu\chi&2\mu\phi\end{pmatrix}.
\ee
Hence $E\geq0$ and every member of the family is stable (see also
Ref.~\cite{bnrt} for the stability of this class of models). At the vacua one has
$W_{ij}=\mathrm{diag}(\pm2\lambda a,\pm2\mu a)$, so that the continuum of
$\chi$-like modes starts at $E=4\mu^2a^2=H^2$ and that of $\phi$-like modes at
$4\lambda^2a^2=N^4H^2$. The zero modes solve $S\eta=0$; there are two
normalizable ones, the translation mode $\eta\propto(\phi',\chi')$ and the modulus
mode $\eta\propto\partial_C\Phi$, which moves the solution along the family,
that is, along the kink moduli space of Ref.~\cite{kinkvariety}. For $N^2\gg1$,
$\partial_C\chi=-\chi/(N^2C)$, so the modulus mode is the profile $\chi$ itself.

\begin{figure}[ht]
\centering
\includegraphics[width=\textwidth]{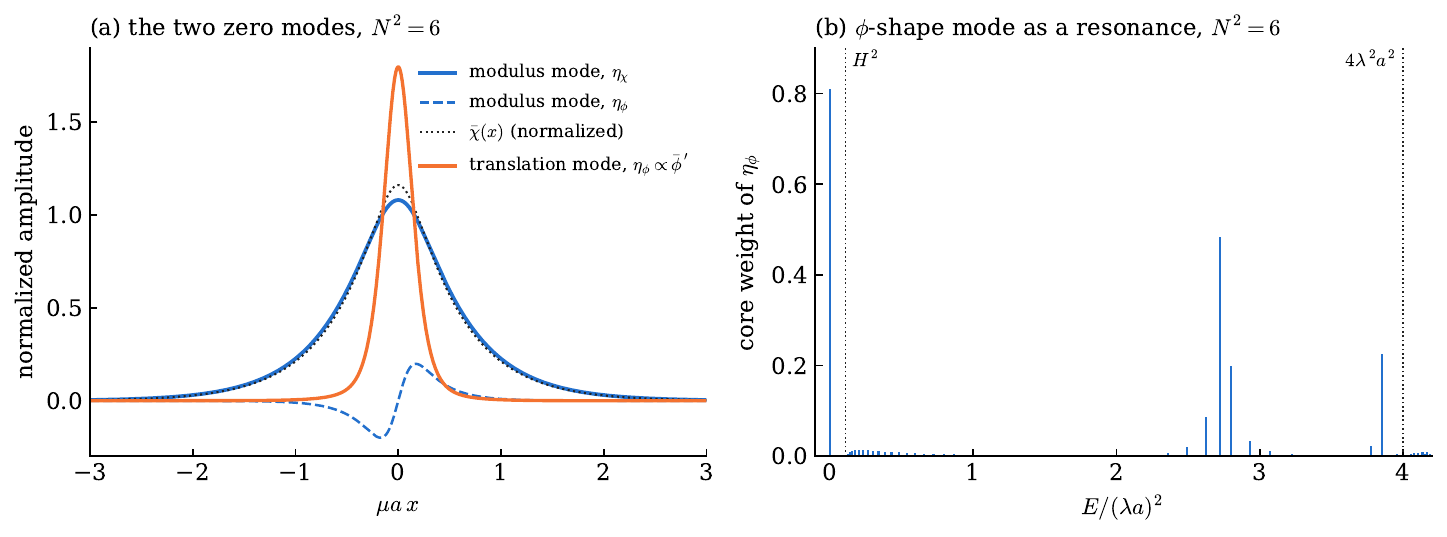}
\caption{Full $2\times2$ fluctuation problem on the exact BPS orbit with $N^2=6$,
$C=a^{2-N^2}$. (a) The two normalizable zero modes: the modulus mode, dominated
by $\eta_\chi$, which coincides with the normalized background $\bar\chi(x)$
(dotted), and the translation mode, dominated by $\eta_\phi\propto\bar\phi'$.
(b) Weight of $\eta_\phi$ in the core $|x|<2/(\lambda a)$ for all states in a box
of size $24/(\mu a)$: besides the zero modes, the $\phi$ shape modes appear as
resonances embedded in the $\chi$ continuum, which starts at $H^2=4\mu^2a^2$.}
\label{fig3}
\end{figure}

We solved the $2\times2$ problem numerically (see Appendix~\ref{app:num}) on the
exact orbits with $C=a^{2-N^2}$ for $N^2=3,6,10,30$. In all cases the only states below $H^2$ are
the two zero modes, and the continuum begins at $H^2$. The modulus mode is
dominated by $\eta_\chi$ (its $\chi$ weight $\|\eta_\chi\|^2/\|\eta\|^2$ is $0.94$, $0.98$, $0.992$, $0.999$),
and the overlap of $\eta_\chi$ with the background $\bar\chi(x)$ is $0.997$,
$0.999$, $0.9997$, $0.99998$ (Fig.~\ref{fig3}a), as expected from
$\partial_C\chi\propto\chi$. The probe result is therefore
confirmed: the $\chi$ profile is the zero mode of the $\chi$ sector, separated
from the continuum by the gap $H^2$. The bound states of the $\phi$ block, the
shape modes of the kink, lie inside the $\chi$ continuum and become resonances
(Fig.~\ref{fig3}b). Their positions $E_r$ and widths $\Gamma$, obtained with a
complex absorbing potential (Appendix~\ref{app:num}), are
\begin{center}
\begin{tabular}{ccccc}
\hline
$N^2$ & $E_r^{(1)}/\lambda^2a^2$ & $\Gamma^{(1)}/\lambda^2a^2$ & $E_r^{(2)}/\lambda^2a^2$ & $\Gamma^{(2)}/\lambda^2a^2$\\
\hline
3 & 2.816 & 0.166 & 3.928 & 0.030\\
6 & 2.733 & 0.067 & 3.850 & 0.016\\
10 & 2.789 & 0.025 & 3.866 & 0.005\\
\hline
\end{tabular}
\end{center}
We attribute the two resonances to the shape mode ($E=3\lambda^2a^2$) and the
threshold state ($E=4\lambda^2a^2$) of the Type I kink, shifted downward by the
broadening of the core caused by $\chi\neq0$ and coupled to the $\chi$ continuum.
The resonances become increasingly sharp: the relative widths
$\Gamma^{(1)}/E_r^{(1)}=0.059$, $0.025$, $0.009$ decrease with $N^2$. In units of the
gap, however, $\Gamma^{(1)}/H^2\simeq0.37$, $0.60$, $0.62$ does not decrease, since the
scale $\lambda^2a^2=N^4H^2/4$ grows; the thin-wall limit makes the shape modes
long-lived compared with their own frequency and pushes them far above the gap,
but, in the range computed, it does not make their widths small in units of
the gap.

\textit{Outer branch.} For the solutions \eqref{outer} with $N^2=2$, the probe
potential is
\be\label{U0-outer}
U_0=2\lambda\mu(\phi^2-a^2)+4\mu^2\phi^2=H^2+8\mu^2(\phi^2-a^2)
=H^2+\frac{2H^2}{\sinh^2[H(x+x_0)]},\qquad x>0,
\ee
with the boundary condition $\eta'(0)=2\mu\phi_b\,\eta(0)=-H\coth(Hx_0)\,\eta(0)$
inherited from $\chi'(0)=W_\chi(0)$; it comes from the second variation of
the boundary term in Eq.~\eqref{Etot}, $W\supset\mu\phi_b\chi(0)^2$. On the whole line, for even modes, this is
equivalent to adding $-2H\coth(Hx_0)\,\delta(x)$ to $U_0$. Since
$-d^2/dx^2+U_0=S_0^\dagger S_0$ with $S_0=-d/dx+2\mu\phi$ and the boundary term vanishes,
$E\geq0$; the only zero mode is $\eta_0\propto\chi$, and the continuum starts at
$H^2$. The term $8\mu^2(\phi^2-a^2)$ is positive because $\phi^2>a^2$ on this
branch; on the kinks the same term is negative and forms the P\"oschl--Teller
well of Eq.~\eqref{U0}.

For the full problem on $x\geq0$, the brane fixes $\phi(0)$, so $\eta_\phi(0)=0$,
and the boundary term in Eq.~\eqref{Etot} gives for $\chi$ the condition
$(S\eta)_\chi(0)=0$. Integrating by parts,
$\langle\eta,S^\dagger S\eta\rangle=\|S\eta\|^2-\eta(0)\cdot(S\eta)(0)=\|S\eta\|^2$,
so the operator is again non-negative. At the vacuum $(-a,0)$ both eigenvalues of
$W_{ij}$ are negative, so the solutions of $S\eta=0$ form a two-dimensional space
of normalizable functions, and the condition $\eta_\phi(0)=0$ leaves exactly one
zero mode. It is $\partial\Phi/\partial\chi_b$ at fixed $\phi_b$, the modulus of
the solutions \eqref{orbit-N2}; the translation mode is removed by the brane.
We solved the problem numerically on the exact backgrounds (Appendix~\ref{app:num}).
For $Hx_0=0.8$ and $2$ and $0.001\leq\chi_b/a\leq1$ the spectrum consists of the
zero mode and a continuum that starts at $H^2$; there are no states in between.
This statement is numerical and restricted to the parameters investigated; in
particular, we have not explored the vicinity of the separatrix of
Eq.~\eqref{bound}, where the solution spends a long interval near the critical
point $(0,\sqrt2\,a)$ and the spectrum could change (the separatrix lies at
$\chi_b\simeq2.76a$ for $Hx_0=0.8$ and $2.36a$ for $Hx_0=2$, outside the range
studied).
The zero mode coincides with $\partial\Phi/\partial\chi_b$ to numerical
precision, and the overlap of its $\chi$ component with the probe zero mode
\eqref{chi-outer} is
\begin{center}
\begin{tabular}{cccc}
\hline
$\chi_b/a$ & 0.3 & 0.6 & 1.0\\
\hline
$Hx_0=0.8$ & 0.99998 & 0.99968 & 0.99730\\
$Hx_0=2.0$ & 0.99996 & 0.99938 & 0.99449\\
\hline
\end{tabular}
\end{center}
while the norm ratio $\|\eta_\phi\|/\|\eta\|$ grows from $0.06$--$0.07$ to $0.21$--$0.25$ over
the same range (the weight $\|\eta_\phi\|^2/\|\eta\|^2$ from $0.004$--$0.006$ to
$0.04$--$0.06$).
The probe results are therefore stable under backreaction.

\section{The de Sitter brane analogue}\label{wall}

\textit{Graviton problem of a de Sitter brane.} Consider a brane in a
$D$-dimensional bulk with metric
\be\label{metric}
ds^2=e^{2A(z)}\left(\hat g_{\mu\nu}dx^\mu dx^\nu+dz^2\right),
\ee
where $\hat g_{\mu\nu}$ is a de Sitter metric $dS_{D-1}$ with Hubble rate $H$ and
$z$ is the conformal coordinate transverse to the brane. The
transverse-traceless perturbations of the brane metric,
$ds^2=e^{2A}[(\hat g_{\mu\nu}+h_{\mu\nu})dx^\mu dx^\nu+dz^2]$ with
$h_{\mu\nu}=e^{-(D-2)A/2}\psi(z)\,\epsilon_{\mu\nu}(x)$, obey \cite{kr,dewolfe00,csaki00,garriga00,Brito:2001hd}
\be\label{grav}
-\psi''+V_D\psi=m^2\psi,\qquad
V_D=p^2A'^2+pA'',\qquad p=\frac{D-2}{2},
\ee
with $-d^2/dz^2+V_D=(-d/dz+pA')^\dagger(-d/dz+pA')$ and zero mode
$\psi_0=e^{pA}$. In the probe sector of Sec.~\ref{fluct} the
field $\chi$ is the zero mode of $U_0$, so that $U_0=\chi''/\chi=A'^2+A''$ with
$A\equiv\ln\chi$. This is the graviton potential \eqref{grav} with $p=1$, that is,
$D=4$: the $\chi$ sector of the soliton has the structure of the graviton sector
of a $dS_3$ brane in a four-dimensional bulk. Such a rewriting is possible for
any zero mode; the physical content lies in the form of $A$, to which we now
turn.

\textit{The outer branch is the Karch--Randall brane.} With a negative bulk
cosmological constant, $\Lambda_{(4)}=-3/L^2$, a $Z_2$-symmetric $dS_3$ brane with
Hubble rate $H$ is the four-dimensional Karch--Randall brane \cite{kr}. In the
coordinates \eqref{metric},
\be\label{A-KR}
e^{A(z)}=\frac{HL}{\sinh[H(|z|+z_0)]},\qquad \sinh(Hz_0)=HL ,
\ee
where the second relation normalizes $e^{A(0)}=1$. The Israel junction condition
gives $-A'(0^+)=\kappa^2\sigma/4$, with $\kappa^2=8\pi G$, that is,
\be\label{tension}
\frac{\kappa^2\sigma}{4}=H\coth(Hz_0)\equiv\alpha_b,\qquad
\frac{\sigma}{\sigma_{\rm ext}}=HL\coth(Hz_0)=\cosh(Hz_0)>1,
\ee
where $\kappa^2\sigma_{\rm ext}=4/L$ is the critical tension of the flat
Randall--Sundrum brane, reached for $H\to0$ at fixed $L$. The de Sitter brane is
supercritical \cite{kr}; in the terminology of Refs.~\cite{cgs93,cvetic97} it is
a non-extreme wall. Its graviton potential \eqref{grav} with $p=1$ is
\be\label{KR4}
V_4=H^2+\frac{2H^2}{\sinh^2[H(|z|+z_0)]}-2H\coth(Hz_0)\,\delta(z),
\ee
with the normalizable zero mode $\psi_0=e^{A}$ and a continuum starting at
$m^2=H^2$.

\begin{figure}[ht]
\centering
\includegraphics[width=\textwidth]{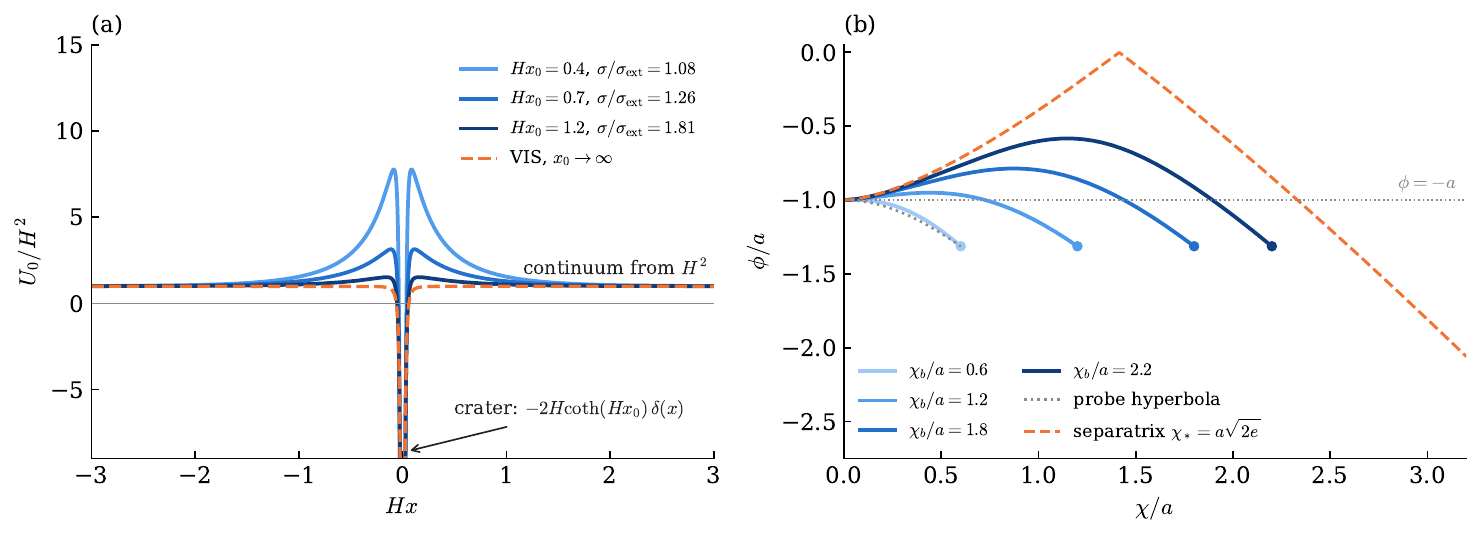}
\caption{The outer branch for $N^2=2$. (a) Probe potential \eqref{U0-outer} on
the whole line, for three values of $Hx_0$, i.e.\ of the boundary value
$\phi_b=-a\coth(Hx_0)$; it coincides with the Karch--Randall volcano
\eqref{KR4}, and the ratio $\sigma/\sigma_{\rm ext}=\cosh(Hx_0)$ of
Eq.~\eqref{tension} is indicated. To display the $\delta$-function at the
brane, $|x|$ is replaced by $\sqrt{x^2+\epsilon^2}$ in the warp factor, with
$H\epsilon=0.015$, and $U_0=A'^2+A''$ is computed from the regularized warp factor; the narrow crater is
the attractive $\delta$-function (clipped), and the regularization lowers the peaks near $x=0$ (up to $|x|\approx5\epsilon$). The dashed line is the flat-bulk (VIS) limit
$x_0\to\infty$. (b) Orbits of the full
system from the brane value $\phi_b=-a\coth1$ for several $\chi_b$ (dots),
obtained by integrating Eqs.~\eqref{bps}; they lie on the curves
\eqref{orbit-N2}. Dotted: the probe hyperbola \eqref{hyperbola} for
$\chi_b=0.6a$. Dashed: the separatrix $\chi_*=a\sqrt{2e}$ of Eq.~\eqref{bound};
orbits beyond it do not reach the vacuum.}
\label{fig5}
\end{figure}

Compare now with the outer branch of Sec.~\ref{model} for $N^2=2$. From
Eq.~\eqref{chi-outer}, $A\equiv\ln(\chi/\chi_b)=\ln\{\sinh(Hx_0)/\sinh[H(x+x_0)]\}$,
which is Eq.~\eqref{A-KR} with $x\leftrightarrow z$ and $x_0\leftrightarrow z_0$,
and the probe potential \eqref{U0-outer}, with the $\delta$-function that
represents the boundary condition, is $V_4$ identically. The soliton reproduces the Karch--Randall graviton problem at every point, not only asymptotically: the anti-de Sitter term $2H^2/\sinh^2$ is the term
$8\mu^2(\phi^2-a^2)$, and the $\delta$-function at the brane is the jump of
$\chi'/\chi=2\mu\phi$. The parameters of the brane are fixed by the boundary
value $\phi_b$:
\be\label{dictionary}
H=2\mu a,\qquad \frac1L=2\mu\sqrt{\phi_b^2-a^2},\qquad
\alpha_b=\frac{\kappa^2\sigma}{4}=2\mu|\phi_b|,\qquad
\frac{\sigma}{\sigma_{\rm ext}}=\frac{|\phi_b|}{\sqrt{\phi_b^2-a^2}} .
\ee
In particular, the jump $2|\phi_b|$ of $\phi$ across the brane measures the
tension, $\kappa^2\sigma=4\mu\cdot2|\phi_b|$, and the Karch--Randall relation
$\alpha_b^2=H^2+L^{-2}$ is the identity $\phi_b^2=a^2+(\phi_b^2-a^2)$, which is the hyperbolic orbit \eqref{hyperbola}
evaluated at the brane. The critical limit $\sigma\to\sigma_{\rm ext}$ is $|\phi_b|\to\infty$ ($x_0\to0$, $HL\to0$); at fixed
$H=2\mu a$ this means $L\to0$, and a flat Randall--Sundrum brane at finite $L$ is
reached instead for $a\to0$ ($H\to0$) at fixed $\phi_b$, with $1/L\to2\mu|\phi_b|$. Finally, the opposite limit $\phi_b\to-a$
($x_0\to\infty$) is the flat bulk, $L\to\infty$, in which
$\kappa^2\sigma\to4H$, i.e.\ $H=2\pi G\sigma$. As shown in Sec.~\ref{fluct}, the
zero mode is the modulus $\chi_b$ of the solutions and survives the
backreaction of $\chi$ on $\phi$. The potential and the orbits are shown in
Fig.~\ref{fig5}.

The interpretation of the zero mode requires a qualification. Einstein gravity
in $2+1$ dimensions has no local propagating degrees of freedom, so the
normalizable massless mode of the transverse-traceless operator does not
describe a propagating graviton on the $dS_3$ worldvolume, as it would for a
$dS_4$ brane in $AdS_5$. Its role is to induce three-dimensional Einstein
gravity on the brane, with the effective Newton constant computed in
Sec.~\ref{holo}, Eq.~\eqref{G3}. The correspondence established here is
between operators: the $\chi$ fluctuation operator is the transverse-traceless
operator, and the BPS modulus reproduces the profile of its massless mode.

\textit{Flat-bulk limit and thin-wall limit: the VIS wall.} For $x_0\to\infty$
the outer branch becomes $\phi=-a$ on $x>0$, $\chi\propto e^{-H|x|}$ and
$U_0=H^2-2H\delta(x)$. The same problem is obtained, without any boundary, from
the ordinary kinks in the thin-wall limit. From Eq.~\eqref{sol},
\be\label{A-soliton}
A=\ln\chi=\ln a+\frac{2}{N^2}\ln\left[\sech\left(\frac{N^2x}{\delta}\right)\right]
\;\xrightarrow{\;N\to\infty\;}\;\ln a-H|x| ,
\ee
and correspondingly
\be\label{U0-thin}
U_0\;\xrightarrow{\;N\to\infty\;}\;H^2-2H\,\delta(x),
\ee
since $\frac{2N^2}{\delta^2}\sech^2(N^2x/\delta)\to\frac4\delta\,\delta(x)=2H\,\delta(x)$.
This is the graviton problem of the VIS domain wall in four-dimensional flat
spacetime \cite{vilenkin83,ipser84}, the $L\to\infty$ limit of the
Karch--Randall brane. The limit is geometric and spectral: at fixed $a$ and
$\mu$ the soliton energy $E_{\rm BPS}=\frac43\lambda a^3$ diverges as $N^2\to\infty$,
whereas the tension $\sigma=H/2\pi G$ of the wall stays finite, so the soliton
energy is not identified with the tension, which in any case involves Newton's
constant, not determined by the model. The metric of the VIS wall is
\be\label{VIS}
ds^2=dr^2+(1-H|r|)^2\,ds^2_{dS_3},\qquad H=2\pi G\sigma ,
\ee
and in the conformal coordinate $z$, with $|z|=-H^{-1}\ln(1-H|r|)$ and
$\mathrm{sgn}\,z=\mathrm{sgn}\,r$, it takes the form
\eqref{metric} with
\be\label{A-VIS}
A_{\rm VIS}(z)=-H|z|,\qquad V_4=H^2-2H\,\delta(z).
\ee
The kinks thus give a smooth, thick version of the VIS wall, with
$x\leftrightarrow z$ and $H=2/\delta$; the constant $\ln a$, or more generally
$\ln\chi_0=\frac{1}{N^2}\ln(a^2/C)$, only fixes the normalization $e^{A(0)}$ of the
warp factor, so that the whole family \eqref{exact-orbit} maps onto the same
wall, and its modulus corresponds to the constant shift of $A$, whose zero mode
is the graviton zero mode $e^{A}$. The two routes to the VIS wall are
independent and refer to different values of the couplings: the outer branch
reaches it at $N^2=2$, through the flat-bulk limit $x_0\to\infty$ of the
Karch--Randall brane, while the kinks reach it as $N^2\to\infty$, where the
thickness $\delta$ of $\chi$ is much larger than the width $1/(\lambda a)$ of
$\phi$. In particular, the Karch--Randall correspondence and its flat-bulk limit
hold entirely at $N^2=2$, where the two widths coincide and the elliptic orbit of
the Type II solution degenerates.

\textit{A gravitating wall with the soliton profile.} For $N^2>2$ the warp factor
defined by the kinks, $e^{A}=\chi/a=[\sech(kz)]^{q}$ with $q=2/N^2$ and
$k=N^2/\delta=N^2H/2$ (so that $qk=H$), has a direct gravitational meaning. Here $\chi$ is the
profile \eqref{sol}; equivalently, $e^{A}$ is the $\chi$ zero mode of the Type I
kink, Eq.~\eqref{U0}. It is an exact solution of four-dimensional Einstein
gravity coupled to a real scalar field $\varphi$ with a potential
$\mathcal{U}(\varphi)$, $S=\int d^4x\sqrt{-g}\,[R/2\kappa^2-\frac12(\partial\varphi)^2-\mathcal{U}]$:
it is the thick domain wall of Goetz \cite{goetz90} (with his parameter $q$), whose global structure was analysed by Wang and Letelier
\cite{wl95}; see also Ref.~\cite{wang02}. For the metric \eqref{metric} with
$D=4$ the Einstein equations reduce to
\be\label{einstein}
\kappa^2\varphi'^2=2\left(A'^2-A''-H^2\right),\qquad
\kappa^2e^{2A}\,\mathcal{U}=-\left(A''+2A'^2-2H^2\right),
\ee
and the first one can be solved for $\varphi$ only if $A'^2-A''-H^2\geq0$. For the
soliton profile
\be\label{nec}
A'^2-A''-H^2=H(k-H)\,\sech^2(kz)=\frac{N^2-2}{2}\,H^2\sech^2(kz),
\ee
which is positive for $N^2>2$. Integrating Eqs.~\eqref{einstein},
\be\label{gravwall}
\kappa\varphi=\beta\,\mathrm{gd}(kz),\qquad
\kappa^2\,\mathcal{U}(\varphi)=\frac{N^2+4}{2}\,H^2
\cos^{2(N^2-2)/N^2}\!\left(\frac{\kappa\varphi}{\beta}\right),\qquad
\beta=\frac{2}{N^2}\sqrt{N^2-2},
\ee
for $|\kappa\varphi|\leq\pi\beta/2$, with the Gudermannian function of
Eq.~\eqref{gd}. The scalar is a kink between $\kappa\varphi=\pm\pi\beta/2$, at which
$\mathcal{U}=0$, and it is a field redefinition of the soliton field itself:
since $\sin\mathrm{gd}(kz)=\tanh(kz)$, $\kappa\varphi=-\beta\arcsin(\phi/a)$ on the
solution \eqref{sol}. The bulk is asymptotically flat, $A\to-H|z|+q\ln2$, so the
geometry is a thick wall that reduces to the VIS wall, with the same Hubble rate
$H=2/\delta$, in the thin-wall limit $N^2\to\infty$, where $\beta\to0$ and
$-A'(0^\pm)\to\pm H$, i.e.\ $\kappa^2\sigma\to4H$.

The solution itself is known; the new element is its relation to the soliton. Since
the transverse-traceless graviton equation \eqref{grav} does not involve the
scalar, its potential for this gravitating wall is
$A'^2+A''=H^2[1-(1+N^2/2)\sech^2(N^2z/\delta)]$, which is the probe potential \eqref{U0} of the soliton for every $N^2>2$, at any thickness. The identity is automatic once $A=\ln(\chi/a)$; its content is
that this $A$ is sourced by a real scalar field, which is guaranteed by
Eq.~\eqref{nec}. For $N^2=2$ the scalar is constant and $\kappa^2\mathcal{U}=3H^2$:
the solution is pure de Sitter space in $dS_3$ slicing, with no wall.

Several caveats should be stated. The surfaces $z\to\pm\infty$, where the scalar
reaches its vacua, lie at finite proper distance, of order $1/H$, and the $z$
chart is incomplete. The spacetime is conformally flat, and its curvature
invariants vanish there; for $N^2>4$ these surfaces are Rindler-type horizons,
through which the spacetime can be extended (non-analytically), while for
$2<N^2<4$ they are non-scalar curvature singularities, at which the energy
density measured by infalling observers diverges as
$(\tau_\infty-\tau)^{(N^2-4)/2}$, in agreement with the critical surface energy
found in Ref.~\cite{wl95}. The potential \eqref{gravwall} is not analytic at its
zeros, where it behaves as $|\Delta\varphi|^{2(N^2-2)/N^2}$; for $N^2<4$ its derivative
diverges there. The borderline case $N^2=4$, with
$\kappa^2\mathcal U=4H^2\cos(\kappa\varphi/\beta)$, separates the two behaviours:
the energy density measured by infalling observers then tends to a finite,
nonzero value. Finally, we have not analyzed the scalar (bending) sector of
the gravitating wall, whose stability for thick de Sitter walls requires a
separate study \cite{kks02,gv91}. We have checked
Eqs.~\eqref{einstein}--\eqref{gravwall}, the scalar field equation and the
coincidence of the graviton potential with Eq.~\eqref{U0} numerically for
$N^2$ between $2.5$ and $50$.

In all these cases the continuum starts at $m^2=H^2$, the gap of Sec.~\ref{fluct}.
For a $dS_3$ worldvolume the cosmological constant is $\Lambda_3=H^2$, so the gap equals $\Lambda_3$. The threshold $m^2=H^2$ is also the lower edge of the
principal series of massive scalar fields on $dS_d$,
$m^2>\big(\frac{d-1}{2}\big)^2H^2$ with $d=3$; the same threshold bounds the
Kaluza--Klein continuum of de Sitter branes in general (it gives the gap
$\frac94H^2$ for $d=4$ \cite{garriga00,kehagias02}). The continuum states of the
soliton thus correspond to principal-series particles on the brane, and the
resonances of Sec.~\ref{fluct} to unstable massive excitations of the wall
that decay into them.

\textit{What is generic and what is not.} Two features of this correspondence
are generic. Any normalizable zero mode $\psi_0$ can be written as $e^{A}$, with
$U=A'^2+A''$; and a field of mass $m$ in the vacuum has a zero mode decaying as
$e^{-m|x|}$ and a continuum starting at $m^2$, so that, if the core is much
thinner than $1/m$, the potential approaches $m^2-2m\,\delta(x)$. What is not
generic is the existence of a normalizable \emph{zero} mode in a sector that is
massive in the vacuum: for an isolated kink such a sector has at most massive
bound states. Here the zero mode exists because the solutions form a degenerate
BPS family, and it is the modulus mode, of the kink moduli space
\cite{kinkvariety} or of the outer solutions \eqref{orbit-N2}. Nor is the form
of $A$ adjusted: on the outer branch the anti-de Sitter term, its coefficient
and the $\delta$-function at the brane are all fixed by the first-order
equations together with the boundary term of Eq.~\eqref{Etot}, and the brane
tension is a boundary value of the field. The results
of this paper therefore do not rest on the form of the potential alone, but on
the chain that connects it, through the modulus, to the exact kinematics of
Sec.~\ref{rindler} and the temperature of Sec.~\ref{holo}.

\textit{Other dimensions.} On the outer branch with general $N^2$,
Eq.~\eqref{chi-outer} reads $\chi=\chi_b\,e^{pA}$ with $e^{A}$ given by
Eq.~\eqref{A-KR}, with $H$ replaced by the Hubble rate $H_D=\lambda a$ of the
$D$-dimensional brane (equal to $2\mu a$ only for $N^2=2$), and $p=2/N^2$. Since $\chi$ is the zero mode,
$U_0=\chi''/\chi$ is then the Karch--Randall graviton potential
\eqref{grav} in $D=2+4/N^2$ dimensions, with the gap $p^2H_D^2=4\mu^2a^2$; for
example, $N^2=4/3$ gives a $dS_4$ brane in $AdS_5$ with the known gap $\frac94H_D^2$
\cite{garriga00,kehagias02}. For the ordinary kinks one would instead identify
$\chi=e^{pA}$, i.e.\ $A=\frac{2}{D-2}\ln\chi$, which gives
$A\to\frac{2}{D-2}\left(\ln a-2\mu a\,|x|\right)$ and hence
\be\label{H-D}
H_D=\frac{2}{D-2}\,2\mu a=\frac{2}{D-2}\,\frac{2}{\delta},
\ee
whose $D=5$ counterpart is a $dS_4$ brane in a flat bulk \cite{kehagias02}. These
are consistent analogues for any $D$; as discussed in Sec.~\ref{holo}, the
temperature, combined with the entropy prescription of Refs.~\cite{volo0,volo},
is compatible only with $D=4$.

\section{Exact Rindler interpretation of the soliton orbits}\label{rindler}

In Refs.~\cite{Brito:2012gp,Bazeia:2016pra} temperature was introduced by
identifying the BPS solutions with the coordinates of an accelerated observer.
For the Type II solution \eqref{typeII} this is the coordinate transformation
from the target space $(\phi,\chi)$ to a plane $(\tilde t,\tilde z)$,
\be\label{map}
\phi=-\alpha a\,\tilde t(\tau),\qquad \chi=\alpha a\sqrt{\lambda/\mu-2}\;\tilde z(\tau),\qquad
\tilde t=\alpha^{-1}\tanh(\alpha\tau),\quad \tilde z=\alpha^{-1}\sech(\alpha\tau),
\ee
with $\tau\equiv x$ identified with Euclidean time and $\alpha=2\mu a$ \cite{Bazeia:2016pra}
(the sign of $\phi$ is chosen to match the kink \eqref{typeII}; the opposite
sign describes the anti-kink).
In this identification the coordinate $x$ transverse to the wall plays the role
of the time of the observer, so that the orbit in field space is read as a
worldline. The field equations are thus rewritten as the
trajectory $\tilde t^2+\tilde z^2=\alpha^{-2}$ of an observer, whose acceleration is defined in
the target space and is related to the curvature $d^2\chi/d\phi^2$ of the orbit
\cite{Bazeia:2016pra}. The temperature of the system is interpreted through the fact that the
soliton, following an accelerated orbit, is a Rindler observer experiencing a
thermal bath \cite{Brito:2012gp};
in Refs.~\cite{Brito:2012gp,Bazeia:2016pra} it was used to describe a
superconducting condensate, with $2\mu a$ and $\lambda a$ playing the roles of the
temperature and of the critical temperature. Its Rindler interpretation,
however, required small velocities: the acceleration
$\sqrt{a_\mu a^\mu}=\alpha-\frac12\alpha(\alpha\tau)^2+\dots\simeq\alpha$ is constant
only for $\alpha\tau\ll1$, and the soliton then experiences the Unruh temperature
$T_U=\alpha/2\pi$ \cite{unruh76,crispino08}. We now show that the same coordinate
transformation describes a uniformly accelerated observer exactly, in a suitable
time coordinate.

\textit{Hyperbolic coordinates.} In Minkowski space,
$ds^2=-dT^2+dX^2+d\mathbf{y}_\perp^2$, where $\mathbf{y}_\perp$ denotes the
transverse directions, consider
\be\label{hypcoords}
T=\xi\tan(\alpha t),\qquad X=\xi\sec(\alpha t),
\qquad |\alpha t|<\frac{\pi}{2},\;\;\xi>0 ,
\ee
which cover the Rindler wedge $X>|T|$, since $X^2-T^2=\xi^2$. The cross terms
cancel and
\be\label{hypmetric}
ds^2=-\alpha^2\xi^2\sec^2(\alpha t)\,dt^2+d\xi^2+d\mathbf{y}_\perp^2 .
\ee
The time $t$ is related to the Rindler time $\eta$ by $\sec(\alpha t)\,dt=d\eta$,
that is, by the Gudermannian function,
\be\label{gd}
\begin{gathered}
\alpha t=\mathrm{gd}(\alpha\eta)\equiv2\arctan\!\left[\tanh\frac{\alpha\eta}{2}\right],\\
\tan\alpha t=\sinh\alpha\eta,\quad \sec\alpha t=\cosh\alpha\eta,\quad
\sin\alpha t=\tanh\alpha\eta,\quad \cos\alpha t=\sech\alpha\eta ,
\end{gathered}
\ee
in terms of which Eq.~\eqref{hypmetric} takes the standard Rindler form
$ds^2=-\alpha^2\xi^2d\eta^2+d\xi^2+d\mathbf{y}_\perp^2$, with $-\infty<\eta<\infty$ mapped onto
$-\pi/2<\alpha t<\pi/2$. The coordinates \eqref{hypcoords} are therefore not a
new frame: they cover the same Rindler wedge, and $t$ is only a
reparametrization of the Rindler time, so that all physical statements about
the accelerated observer, including its Unruh temperature, are unchanged.

\begin{figure}[ht]
\centering
\includegraphics[width=\textwidth]{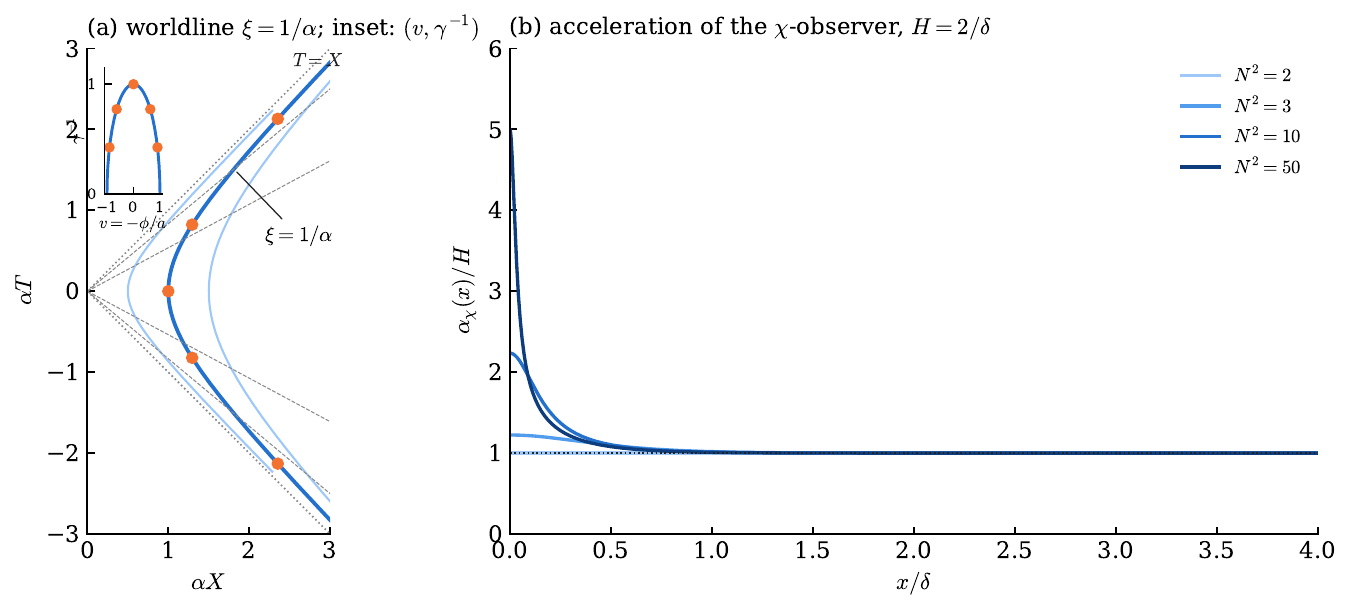}
\caption{(a) Rindler wedge in Minkowski coordinates; the thick curve is the
worldline $\xi=1/\alpha$ of the coordinates \eqref{hypcoords}, with dots at
$\alpha\tau=0,\pm0.75,\pm1.5$ (dashed: lines of constant $\eta$). Inset: the same
points on the circle $(v,\gamma^{-1})=(\tanh\alpha\tau,\sech\alpha\tau)$, which is
the Type II orbit, Eq.~\eqref{typeII-rindler}. (b) Proper acceleration
\eqref{alpha-chi} of the observer defined by $\chi=a\,\sech\psi_\chi$, in units of
$H=2\mu a=2/\delta$: it is constant for $N^2=2$ and tends to $H$ for
$|x|\gtrsim\delta$ for every $N^2$. Panel (a) is a schematic drawn from the
analytical expressions \eqref{hypcoords}--\eqref{vgamma} (see
Appendix~\ref{app:num}).}
\label{fig4}
\end{figure}

\textit{The accelerated observer.} Along $\xi=1/\alpha$ the Rindler time
$\eta\equiv\tau$ is the proper time and the proper acceleration is exactly
$\alpha$ (Fig.~\ref{fig4}a). The velocity and the inverse Lorentz factor are
\be\label{vgamma}
\begin{gathered}
v=\frac{dX}{dT}=\tanh(\alpha\tau)=\sin(\alpha t),\qquad
\gamma^{-1}=\sqrt{1-v^2}=\sech(\alpha\tau)=\cos(\alpha t),\\
v^2+\gamma^{-2}=1 ,
\end{gathered}
\ee
for all $\tau$. In the time $t$ the pair $(v,\gamma^{-1})$ moves on a circle with
angle $\alpha t=\mathrm{gd}(\alpha\tau)$ (inset of Fig.~\ref{fig4}a). This is the
circle of Refs.~\cite{Brito:2012gp,Bazeia:2016pra}, obtained here in Lorentzian
signature without a Wick rotation. The relation between circular and hyperbolic
functions through the Gudermannian, and its use in special relativity, are
classical (see, e.g., Refs.~\cite{dlmf,rindler06,dattoli10}); what is new is its identification
with the soliton profiles.

\textit{Type II orbit.} With $x\equiv\tau$ and $\alpha=2\mu a$, the Type II solution \eqref{typeII} reads
\be\label{typeII-rindler}
-\frac{\phi}{a}=v(\tau),\qquad \frac{\chi}{a\sqrt{\lambda/\mu-2}}=\gamma^{-1}(\tau),
\ee
and the elliptic orbit is the identity $v^2+\gamma^{-2}=1$. The soliton is, for
all $x$, the velocity profile of an observer with constant proper acceleration
$2\mu a$. Since the Unruh temperature depends only on the proper acceleration of
the worldline, $T_U=\mu a/\pi$ holds at every point of the orbit.
Comparing with Eq.~\eqref{map}, $(\tilde t,\tilde z)=(v,\gamma^{-1})/\alpha$: the Euclidean circle
of Refs.~\cite{Brito:2012gp,Bazeia:2016pra} is the exact hodograph of a Lorentzian
Rindler motion, so the coordinate transformation \eqref{map} needs no
small-velocity approximation.

\textit{Non-elliptic orbit.} For the solution \eqref{sol} the two fields carry
different scales. The field $\phi$ gives $-\phi/a=\tanh(\lambda ax)=v$ with
acceleration $\alpha_\phi=\lambda a=N^2/\delta$, and then
$\chi/a=[\sech(\lambda ax)]^{2/N^2}=\gamma^{-2/N^2}$; the orbit \eqref{hyper-orbit} is again $v^2+\gamma^{-2}=1$. The field $\chi$ defines its own observer
through $\chi/a=\sech\psi_\chi(x)$, with rapidity $\psi_\chi$ and proper acceleration
\be\label{alpha-chi}
\alpha_\chi(x)=\frac{d\psi_\chi}{dx}
=2\mu a\,\frac{|\tanh(\lambda ax)|}{\sqrt{1-[\sech(\lambda ax)]^{4/N^2}}} ,
\ee
where $\psi_\chi$ has the sign of $x$, so that $\alpha_\chi$ is even in $x$.
For $N^2=2$ this is constant. For $N^2>2$ it decreases from
$(N/\sqrt2)\,2\mu a$ at the core to
\be\label{acc}
\alpha_\chi\to2\mu a=\frac{2}{\delta}=H\qquad(|x|\gtrsim\delta),
\ee
for every $N^2$ (Fig.~\ref{fig4}b). Outside the core the $\chi$-observer is
uniformly accelerated with the acceleration of the Type II orbit, which equals
the Hubble rate $H$ of the analogue wall of Sec.~\ref{wall}. The two observers
carry the two scales of the model, with $\alpha_\phi/\alpha_\chi=N^2/2$. The
$\chi$-observer is the relevant one for the correspondence of Sec.~\ref{wall},
since $\chi$ is the field whose fluctuation problem reproduces the graviton
sector of the wall; the $\phi$-observer, with the larger acceleration
$\lambda a$, describes the core of the kink.

\textit{Outer branch.} For the solutions \eqref{outer} with $N^2=2$, set
$\tau=x+x_0$ and $\alpha=H$. Then
\be\label{outer-rindler}
-\frac{a}{\phi}=\tanh(H\tau)=v,\qquad
\frac{\chi}{\chi_n}=\frac{1}{\sinh(H\tau)}=\frac{1}{\gamma v},
\qquad\text{i.e.}\qquad
\left(-\frac{\phi}{a},\frac{\chi}{\chi_n}\right)=(\csc\alpha t,\cot\alpha t),
\ee
and the hyperbola \eqref{hyperbola} is the identity $v^{-2}-(\gamma v)^{-2}=1$,
which is the circle $v^2+\gamma^{-2}=1$ divided by $v^2$. The outer branch is
thus the same Rindler motion as the Type II orbit, with proper acceleration $H$
at every point and for every $x_0$, but described by the inverse profiles. The
brane, at $x=0$, sits at the fixed rapidity $Hx_0$, with $v_b=a/|\phi_b|$, and
the dictionary \eqref{dictionary} becomes
\be\label{brane-kinematics}
\frac{\sigma}{\sigma_{\rm ext}}=\gamma_b,\qquad HL=\gamma_bv_b,\qquad
\alpha_b=\frac{H}{v_b}.
\ee
The ratio of the tension to its critical value is the Lorentz factor of the
brane, and the AdS radius is its proper velocity in units of $1/H$. The critical
brane, $\sigma=\sigma_{\rm ext}$, corresponds to $v_b\to0$, and the flat-bulk (VIS)
limit to $v_b\to1$. Here $v_b$ is the velocity of the analogue observer defined
by the soliton orbit; identifying it with a velocity of the brane in a
particular frame of the AdS bulk would require an additional construction.

This matches the kinematics of the gravitating brane. For the VIS wall,
seen from either side, the spacetime is flat and the wall is a hyperboloid on
which every point is uniformly accelerated with proper acceleration $H$; in the
planar coordinates of Ref.~\cite{vilenkin83} the part of the metric spanned by
time and the direction normal to the wall is a Rindler metric
\cite{vilenkin83,ipser84}. For the Karch--Randall brane in $AdS_4$ the proper
acceleration of the brane is $\alpha_b=\kappa^2\sigma/4>H$, but what enters its
thermal properties is the combination $\sqrt{\alpha_b^2-L^{-2}}=H$
\cite{deser97,jacobson98}, which by Eq.~\eqref{brane-kinematics} is
$(H/v_b)\sqrt{1-\gamma_b^{-2}}=H$. In both cases the Rindler observer defined by
the soliton orbit has this acceleration.

\section{Temperature and entropy}\label{holo}

\textit{Unruh and Gibbons--Hawking temperatures.} On the outer branch the
proper acceleration of the orbit is $H$ at every point, Eq.~\eqref{outer-rindler};
for the kinks it tends to $H$ outside the core, Eq.~\eqref{acc}. The Unruh
temperature of the soliton orbit is therefore
\be\label{TU-TGH}
T_U=\frac{H}{2\pi}=T_{GH}=\frac{1}{\pi\delta},
\ee
the Gibbons--Hawking temperature \cite{GH} of the $dS_3$ worldvolume of the
analogue brane. This agrees with the general result that the temperature seen
by an observer in de Sitter space is set by its acceleration in the flat
embedding space \cite{deser97,jacobson98}: a geodesic observer on the
worldvolume of the VIS wall has embedding acceleration $H$. For the
Karch--Randall brane in $AdS_4$, Deser and Levin \cite{deser97} showed that an
observer with proper acceleration $\alpha_b>1/L$ detects the temperature
\be\label{deser-levin}
T=\frac{\sqrt{\alpha_b^2-L^{-2}}}{2\pi}=\frac{H}{2\pi}.
\ee
With the dictionary \eqref{dictionary},
$\sqrt{\alpha_b^2-L^{-2}}=2\mu\sqrt{\phi_b^2-(\phi_b^2-a^2)}=2\mu a$, so that the
temperature associated with the soliton orbit is the Deser--Levin temperature of the brane for every value of the tension.

\textit{Horizon temperature of the gravitating wall.} For $N^2>2$ the same temperature belongs to an actual gravitational solution, the Goetz wall of
Sec.~\ref{wall}, whose graviton sector coincides with the $\chi$ sector of
the soliton. Writing the $dS_3$ worldvolume in static coordinates,
$\hat g_{\mu\nu}dx^\mu dx^\nu=-(1-H^2\rho^2)dt_s^2+d\rho^2/(1-H^2\rho^2)+\rho^2d\theta^2$, the
vector $\xi=\partial_{t_s}$ is a Killing vector of the full four-dimensional metric
\eqref{metric}, with norm $V=e^{A}\sqrt{1-H^2\rho^2}$. Its surface gravity follows
from $\kappa_s^2=g^{ab}\partial_aV\partial_bV$ at $V=0$:
\be\label{surface-gravity}
g^{ab}\partial_aV\partial_bV=H^4\rho^2+A'^2(1-H^2\rho^2)\;\xrightarrow{\;H\rho\to1\;}\;H^2,
\ee
so $\kappa_s=H$ on the whole Killing horizon $H\rho=1$, independently of $z$ and
of $N^2$. The static observer at the core of the wall ($z=0$, $\rho=0$) is geodesic,
since $A'(0)=0$, and with $e^{A(0)}=1$ it detects $T=\kappa_s/2\pi=H/2\pi$, the
Gibbons--Hawking temperature of the worldvolume. A static observer at $\rho=0$
and $z\neq0$ has proper acceleration $|A'|e^{-A}$ and, by the Tolman relation,
local temperature $H/(2\pi e^{A})$; in the asymptotic region, $|A'|\to H$, this
approaches the Unruh temperature of its acceleration, $T_U=|A'|e^{-A}/2\pi$, with
$T_U/T_{\rm loc}=|A'|/H=\tanh(k|z|)$. The horizon is regular, with $\kappa_s=H$, at every finite $z$, and
each of its generators stays at fixed $z$. As $z\to\pm\infty$ its sections shrink,
and in the asymptotically flat region $\xi$ becomes a boost whose Killing horizon
is a pair of null planes; the surfaces $H\rho=1$ are these planes, and they meet
the null surfaces $z\to\pm\infty$ only along their axis, which is the Rindler
horizon of the static observers at $\rho=0$. For $N^2>4$ the spacetime, and with
it the Killing horizon, extends through $z\to\pm\infty$; for $2<N^2<4$ the axis of
the horizon lies on the singular surfaces of Sec.~\ref{wall}, so that the local
statements above hold but a globally regular (Hartle--Hawking) state is not
guaranteed. Thus, for $N^2>4$, the Unruh temperature of the soliton orbit is the
temperature of a regular Killing horizon of a gravitating wall whose graviton
spectrum is identical to the fluctuation spectrum of the soliton. This does not
by itself make the soliton a thermal system, which rests on the argument of
Refs.~\cite{Brito:2012gp,Bazeia:2016pra}; and the agreement of the two
temperatures follows from the identification $e^{A}=\chi/a$, which fixes the
Hubble rate of the wall to the gap $H^2$ of the $\chi$ sector, rather than from an
independent coincidence of scales. What the gravitating wall adds is that the
temperature assigned by that argument is the temperature of a real horizon.

The correspondence between the soliton thickness and this temperature is the thickness--temperature correspondence of
Refs.~\cite{Brito:2012gp,Bazeia:2016pra,Paulino:2022amx}, now without
approximation. In the dictionary of Ref.~\cite{Bazeia:2016pra}, where $2\mu a$
and $\lambda a$ play the roles of $T$ and $T_c$ (up to the factor $2\pi$), the
two accelerations of Sec.~\ref{rindler} are $\alpha_\chi\leftrightarrow T$ and
$\alpha_\phi\leftrightarrow T_c$, and the regime $N^2=2T_c/T\gg1$ corresponds to
$T\ll T_c$.

\textit{Bulk and horizon entropy.} Consider de Sitter space in $n$ spacetime
dimensions with Hubble rate $H$, vacuum energy density
$\rho=(n-1)(n-2)H^2/(16\pi G_n)$ and horizon radius $r_H=1/H$. Assigning to the
vacuum a temperature $T\propto H$, so that $\rho\propto T^2$, the free energy and
entropy densities are $f=\rho-T\,d\rho/dT=-\rho$ and $s=-\partial f/\partial T=2\rho/T$
\cite{volo0,volo}. The entropy in the Hubble volume $V_H=\Omega_{n-2}r_H^{n-1}/(n-1)$, the volume
of the Hubble sphere in the flat spatial slicing used in Refs.~\cite{volo0,volo}
(the proper volume inside the horizon in the static slicing of
Eq.~\eqref{surface-gravity} is larger, by a factor 2 for $n=3$), then compares with the horizon entropy
$S_{GH}=\Omega_{n-2}r_H^{n-2}/(4G_n)$ as
\be\label{ratio-n}
\frac{s\,V_H}{S_{GH}}=(n-2)\,\frac{T_{GH}}{T}.
\ee
The two entropies coincide only for $T=(n-2)\,T_{GH}$. For $n=4$ this requires
$T=2T_{GH}=H/\pi$, the local temperature of de Sitter space identified by
Volovik from the rate of activation processes such as the ionization of an atom
\cite{volo0}. For $n=3$ it requires $T=T_{GH}$, which is the Unruh temperature \eqref{TU-TGH} of the soliton orbit. For the $dS_3$ wall the
equality reads
\be\label{S-dS3}
S_{\rm Hubble}=S_{GH}=\frac{2\pi r_H}{4G_3}=\frac{\pi}{2G_3H}=\frac{\pi\delta}{4G_3},
\ee
where $G_3$ is the effective Newton constant on the wall. The
$(1+1)$-dimensional model does not determine Newton's constant, but once the
corresponding four-dimensional geometry is introduced, $G_3$ follows from $G_4$
by dimensional reduction of the metric \eqref{metric},
\be\label{G3}
\frac{1}{G_3}=\frac{1}{G_4}\int_{-\infty}^{\infty}e^{2A(z)}\,dz
=\frac{1}{G_4}\int_{-\infty}^{\infty}\frac{\chi^2}{\chi(0)^2}\,dx ,
\ee
with $e^{A}=\chi/\chi(0)$ on the kinks and, in the probe limit, on the outer
branch, so that the
norm of the soliton zero mode fixes the ratio $G_4/G_3$. For the
Karch--Randall brane, Eq.~\eqref{A-KR},
\be\label{G3-KR}
\frac{1}{G_3}=\frac{2HL^2}{G_4}\left[\coth(Hz_0)-1\right]
=\frac{2L}{G_4}\left(\sqrt{1+H^2L^2}-HL\right),
\ee
which tends to $1/(HG_4)$ in the VIS limit $L\to\infty$; there
$S_{GH}=\pi/(2G_4H^2)=\pi\delta^2/(8G_4)$, a direct relation between the soliton
thickness and the horizon entropy. The bulk Killing horizon $H\rho=1$
discussed above has area $\mathcal A_4=(2\pi/H)\int e^{2A}dz$, so that
$\mathcal A_4/4G_4=(2\pi/H)/4G_3=S_{GH}$: the entropy of the worldvolume horizon
equals the Bekenstein--Hawking entropy of the bulk horizon, as found for de
Sitter braneworlds by Hawking, Maldacena and Strominger \cite{hms01}. This
equality is purely geometric and does not rely on the prescription $s=2\rho/T$
used above. Both the entropy of the Hubble volume, with the prescription
above, and the Bekenstein--Hawking entropy of the bulk horizon thus obey the
area law of the cosmological horizon, in the spirit of the holographic
principle \cite{thooft93,susskind95}. The same entropy can also be written in
the Cardy form proposed for $dS_3$ in the dS/CFT correspondence
\cite{strominger01},
\be\label{cardy}
S_{GH}=\frac{2\pi^2}{3}\,c\,\ell\,T_U,\qquad c=\frac{3\ell}{2G_3},\qquad
\ell=\frac1H=\frac\delta2,
\ee
where $\ell\,T_U=1/2\pi$; the temperature that enters is the Unruh temperature of the soliton orbit. This parallels the result of
Ref.~\cite{abp16} for acoustic black holes, where the entropy of the
lower-dimensional analogue, written in Cardy form, reproduces the area law of
the higher-dimensional horizon.

\textit{The role of the dimension.} The two independent requirements, that the
soliton acceleration equal the Hubble rate of the analogue wall
(Sec.~\ref{wall}) and that the bulk entropy at the temperature associated with the soliton
orbit equal the
horizon entropy, single out the same dimension for the kinks:
\begin{center}
\begin{tabular}{ccc}
\hline
Bulk $D$ (wall $dS_{D-1}$) & $T_U/T_{GH}$ from the soliton & $T/T_{GH}$ for $S_{\rm Hubble}=S_{GH}$\\
\hline
4 & 1 & 1\\
5 & 3/2 & 2\\
\hline
\end{tabular}
\end{center}
Using Eq.~\eqref{H-D}, $T_U/T_{GH}=2\mu a/H_D=(D-2)/2$, while
Eq.~\eqref{ratio-n} with $n=D-1$ requires $T/T_{GH}=D-3$. They agree only for
$D=4$. For a five-dimensional bulk the analogue is still possible, but the
temperature associated with the soliton orbit, $\frac32T_{GH}$, is neither the Gibbons--Hawking temperature
nor the local temperature $2T_{GH}$. On the outer branch the field $\phi$ is independent of $N^2$, and
$-a/\phi=\tanh[\lambda a(x+x_0)]$ describes a Rindler observer with acceleration
$\lambda a=H_D$ for every $N^2$, so that $T_U=T_{GH}$ in every dimension
$D=2+4/N^2$ (Sec.~\ref{wall}); the area law at this temperature then selects
$n=3$, i.e.\ $D=4$, and hence $N^2=2$. If instead, as for the kinks, one uses the
$\chi$ observer, whose profile decays at the rate $2\mu a=pH_D$, one finds
$T_U/T_{GH}=(D-2)/2$, and the area law, $T/T_{GH}=D-3$, again selects $D=4$. For
$N^2=2$ the two observers coincide. In both cases the four-dimensional bulk
is singled out. This selection rests on the entropy density $s=2\rho/T$ of the
prescription of Refs.~\cite{volo0,volo}, which is not a general consequence of
Gibbons--Hawking thermodynamics; it should therefore be read as a compatibility
condition between the soliton correspondence and that prescription. The
geometric equality $\mathcal A_4/4G_4=S_{GH}$ derived above holds in any
dimension and does not select $D$.

\section{Conclusions}\label{concl}

We have shown that BPS solutions of a two-field model provide an exact
analogue of a de Sitter brane in four dimensions. On the outer branch of the
first-order equations, bounded by a boundary at which the first field is fixed,
the fluctuation problem of the second field coincides term by term with the
graviton problem of the Karch--Randall brane in $AdS_4$, including the
$\delta$-function at the brane. The Hubble rate is $H=2/\delta$. The boundary
value of the first field fixes the AdS radius and the tension, and the ratio of
the tension to its critical value is the Lorentz factor of the brane; the brane
is thus non-extreme in the sense of Cveti\v{c}, Griffies and Soleng. With the
boundary condition of the brane the coupled fluctuation operator is
non-negative. Its single zero mode, the analogue of the massless graviton mode, which in
$2+1$ dimensions induces gravity on the brane without propagating, is the
modulus of the solutions, and both this mode and the gap $H^2$ survive the
backreaction of the second field. In the limit of a flat bulk the construction reduces to the
Vilenkin--Ipser--Sikivie wall, which is also obtained, without a boundary, as
the thin-wall limit of the ordinary kinks. For $N^2>2$ the probe profile of the second
field is, in addition, the warp factor of Goetz's exact thick de Sitter wall of
four-dimensional Einstein--scalar gravity \cite{goetz90,wl95}, whose scalar is a
field redefinition of the soliton field. Its graviton potential coincides
with the soliton fluctuation potential at any thickness, and in this case the
correspondence relates the soliton to a gravitating wall. For $N^2>4$ that wall
is regular and extendible, and its Killing horizons have surface gravity $H$:
the Unruh temperature of the soliton orbit is then the temperature of a real
horizon of a wall with the same graviton spectrum. For $2<N^2<4$ the wall ends
in curvature singularities at finite proper distance.

In a time coordinate related to Rindler time by the Gudermannian map, the soliton profiles are exact functions of the velocity and the Lorentz factor of a uniformly accelerated observer, which removes the small-velocity approximation
of earlier work. On the outer branch the acceleration is $H$ everywhere, and
the Karch--Randall relation between tension, Hubble rate and AdS radius is an
identity of the orbit. The Unruh temperature of the orbit is therefore the
Gibbons--Hawking temperature of the brane, $T_U=T_{GH}=1/(\pi\delta)$, which is
also its Deser--Levin temperature in the AdS bulk. In $2+1$ dimensions this is the temperature at which the bulk entropy of the Hubble volume equals
the horizon entropy, a condition that, within the thermodynamic prescription
of Volovik, singles out a four-dimensional bulk.

The construction has limitations. The model contains no dynamical gravity, so
the four-dimensional Newton constant is not determined, and the brane itself is not dynamical: the
jump of the first field requires a localized source, introduced here as a
boundary term equal to the superpotential, which also produces the
$\delta$-function and the degeneracy in $\chi_b$. The correspondence concerns
the transverse-traceless graviton sector; the bending mode of gravitating
walls \cite{gv91,garriga00} has no counterpart here. The degeneracy of the solutions in their modulus is
classical; it is expected to be lifted by quantum corrections
\cite{kinkvariety}, which could select a preferred member of the family.
Natural extensions are a field-theoretic model of the source, for example a
thin kink of a heavier field, the study of the decay of the resonant
excitations of the wall in the language of de Sitter quantum fields, and the
embedding of the outer branch in supergravity, along the lines of
Ref.~\cite{Brito:2001hd}.

\begin{acknowledgments}
{\sloppy We would like to thank CNPq, CAPES and FAPESQ-PB. F.~A.~Brito acknowledges CNPq
(Grant no.~309092/2022-1) and Para\'\i ba State Research Support Foundation
(Universal FAPESQ) for financial support. Parts of the analysis, the numerical
code and the text were developed with the assistance of the AI model Claude
(Anthropic) and were verified by the authors, who take full responsibility for
the content.\par}
\end{acknowledgments}

\appendix

\section{Numerical methods}\label{app:num}

We use units $a=\mu=1$, so that $\lambda=N^2$, $\delta=1$ and $H=2$.
The exact BPS backgrounds on the orbits \eqref{exact-orbit} were obtained by
integrating the first-order equations \eqref{bps} from $x=0$, with $\phi(0)=0$ and
$\chi(0)=\chi_0$ fixed by Eq.~\eqref{exact-orbit}, using an eighth-order
Runge--Kutta method (DOP853, relative and absolute tolerances $10^{-12}$ and
$10^{-14}$), and extended to $x<0$ by the symmetry $\phi(-x)=-\phi(x)$,
$\chi(-x)=\chi(x)$. The $2\times2$ fluctuation operator was discretized with
second-order finite differences and Dirichlet conditions on
$|x|\leq10$, with $14001$ grid points ($40001$ for $N^2=30$), and its lowest
eigenvalues were computed by shift-invert Lanczos iteration. The two zero modes
are reproduced with $|E|/H^2<10^{-2}$ in all cases, converging as the square of
the grid spacing; this discretization of $-d^2/dx^2+V_{ij}$ does not preserve the
factorization $S^\dagger S$ exactly. Discretizing instead $S$ itself, as for the
outer branch below, and diagonalizing $S^{\rm T}S$ with Dirichlet conditions at
$|x|=14$ gives the two zero modes with $|E|/H^2<10^{-10}$ for $N^2=3$, $6$, $10$ and
$30$, and the continuum above $H^2$ (up to the box shift), with no states in
between. The resonances of Fig.~\ref{fig3}b were obtained by full
diagonalization on $|x|\leq12$ with $3001$ points. Their positions and widths
were computed by adding a complex absorbing potential
$-i\gamma_c\,(|x|-8)^2\,\theta(|x|-8)$ to both channels on $|x|\leq22$ (grid spacing
$\min(0.01,0.06/N^2)$) and reading $E_r-i\Gamma/2$ from the complex eigenvalue
with the largest weight of $\eta_\phi$ in the core; the results are independent
of $\gamma_c\in[0.5,2]$ to the digits quoted, and for $N^2=3$ they agree with an
independent determination from the scattering phase shift of the $\chi$
channel; the bound states of
Eq.~\eqref{U0} and of $V_{\chi\chi}$ in Fig.~\ref{fig2} by tridiagonal
diagonalization on $|x|\leq4$ with $16001$ points. For the outer branch the
backgrounds were obtained by integrating Eqs.~\eqref{bps} from the brane values
$(\phi_b,\chi_b)$ with the same integrator, and the orbits \eqref{orbit-N2} are
reproduced to $10^{-11}$. The $2\times2$ operator on $0\leq x\leq14$ was written
as $S^{\rm T}S$ with a first-order discretization of $S$ on $28000$ intervals,
$\eta_\phi(0)=0$ and Dirichlet conditions at the far end; the condition
$(S\eta)_\chi(0)=0$ is then natural, and the operator is manifestly
non-negative. The lowest continuum states approach $H^2$ as the inverse square
of the box size, and the zero mode agrees with a finite-difference derivative
of the background with respect to $\chi_b$. The probe potential \eqref{U0-outer}
agrees with Eq.~\eqref{KR4} to $10^{-14}$. Figures~\ref{fig1},
\ref{fig2}b and \ref{fig4} are evaluated directly from the analytical
expressions in the text; in Fig.~\ref{fig5}a the potential $A'^2+A''$ of the
regularized warp factor is obtained by finite differences on a grid of
$240001$ points. All computations used Python with NumPy and SciPy, and
the figures were produced with Matplotlib. The code for the numerical analysis
and for all figures was written with AI assistance (see the Acknowledgments) and was checked and run
by the authors; every
plotted curve is derived directly from the analytical expressions and the
numerical solutions described here. The code is available from the authors
upon request.

\end{document}